\documentclass[final,5p,times,twocolumn]{elsarticle}
\usepackage{graphicx}
\usepackage{amsmath}
\usepackage{placeins}
\usepackage{flafter}
\usepackage[colorlinks=true,linkcolor=blue,citecolor=blue]{hyperref}

\journal{Physics Letters B}

\begin{document}
\begin{frontmatter}
\title{Charge-Dependent Flow Fluctuations from Event-by-Event Electromagnetic Fields in Heavy-Ion Collisions}
\author[usst]{Lin-Jian Li}
\author[imp]{Diyu Shen\corref{cor}}
\ead{dyshen@impcas.ac.cn}
\author[usst]{Xin-Li Zhao\corref{cor}}
\ead{zhaoxinli@usst.edu.cn}
\cortext[cor]{Corresponding authors}
\address[usst]{School of Physics, Faculty of Basic Sciences, University of Shanghai for Science and Technology, Shanghai 200093, China}
\address[imp]{State Key Laboratory of Heavy Ion Science and Technology, Institute of Modern Physics, Chinese Academy of Sciences, Lanzhou, 509 Nanchang Road, Lanzhou 730000, China}

\begin{abstract}
The electromagnetic fields in heavy-ion collisions have gained wide interest not only because of their extreme strength (tens of thousands of times stronger than typical neutron-star magnetic fields), but also because of their critical role in the novel chiral anomaly transport phenomenon, known as the chiral magnetic effect. Charge-dependent collective flow has been used to investigate the electromagnetic response of the quark-gluon plasma (QGP). However, fluctuations in the electromagnetic fields remain largely unexplored experimentally. In this work, we study how event-by-event electromagnetic field fluctuations affect the charge-dependent flow. We use the iEBE-VISHNU model as in Refs.~\cite{Gursoy:2014aka,Gursoy:2018yai} but with event-by-event Glauber initial conditions in Au+Au collisions at $\sqrt{s_{NN}}=$ 200 GeV. The results show that the fluctuations of electromagnetic fields could induce sizable charge-dependent flow fluctuations which are comparable to the strength of the event-averaged charge-splitting effects. We study the in-plane and out-of-plane fluctuations using flow coefficients $\Delta v_n = v_n^+ - v_n^-$ and the corresponding orthogonal quantity $\Delta a_n$ between $\pi^+$ and $\pi^-$. We find that the Gaussian widths of the event-by-event fluctuations increase with impact parameter for both coefficients. We further separate the rapidity-odd and even components of these fluctuations and find that the rapidity-odd components have clear rapidity dependence, whereas the rapidity-even components depend weakly on rapidity.    

\end{abstract}

\end{frontmatter}

\section{Introduction}
\label{sec:intro}
Relativistic heavy-ion collisions produce intense electromagnetic fields along with a deconfined quark-gluon plasma (QGP)~\cite{Skokov:2009qp,BRAHMS:2004adc,STAR:2005gfr}. In non-central collisions, spectator protons generate an average magnetic field predominantly perpendicular to the reaction plane, which is defined by the beam direction and the impact parameter~\cite{Shen:2025unr,Skokov:2009qp}. The magnetic-field strength generally increases with the impact parameter and depends on the species of incident nuclei. With this magnetic field, a possible local $\mathcal{CP}$ violation in the strong interaction can be detected in heavy-ion collisions via an event-by-event electrical charge dipole along the magnetic field, known as the chiral magnetic effect~\cite{Kharzeev:1998kz,Kharzeev:1999cz,Kharzeev:2004ey,Fukushima:2008xe,STAR:2025uxv,STAR:2025vhs}. The STAR Collaboration performed isobaric collisions of $\rm ^{96}_{44}Ru+^{96}_{44}Ru$ and $\rm ^{96}_{40}Zr+^{96}_{40}Zr$ at $\sqrt{s_{NN}}=$ 200 GeV in 2018 to study the chiral magnetic effect (CME), in the hope that the difference in magnetic fields between the two systems would provide an experimental handle on the strength of the CME signal~\cite{STAR:2021mii,STAR:2023ioo}. 

For a given system at a fixed impact parameter, however, the position fluctuations of protons generate strong event-by-event fluctuations in electromagnetic fields, with fluctuation widths that can be comparable to the strength of event-averaged fields. Early calculations showed that the electric and magnetic field components whose signed averages vanish (e.g., the magnetic field along the impact parameter) can be sizable in individual collisions~\cite{Bzdak:2011yy,Deng:2012pc,Zhao:2019crj}. The event-by-event magnetic field direction also fluctuates relative to the reaction plane~\cite{Bloczynski:2012en,Bloczynski:2013mca}, which is reflected in the fluctuations of in-plane and out-of-plane magnetic field projections. Because the electromagnetic fields in heavy-ion collisions vary in space~\cite{Voronyuk:2011jd}, event-by-event fluctuations in the medium volume can change how the QGP samples these fields and thus affect its response.

One way to investigate the electromagnetic response of the QGP is to compare the azimuthal distributions of positively and negatively charged final-state hadrons~\cite{Gursoy:2018yai,Gursoy:2014aka,Mohapatra:2011ku,Tuchin:2011jw,Das:2016cwd,Dubla:2020bdz,Nakamura:2022ssn,Voronyuk:2014rna,Sun:2023adv,Zhang:2022lje}. The Coulomb force from the nuclear charges and Faraday induction, together with the Lorentz force from the magnetic field, act with opposite signs on opposite charges. In a longitudinally expanding medium, the magnetic force is largely balanced by the electric force, and the competition generates a rapidity-odd difference in directed flow, $\Delta v_1 = v_1^+ - v_1^-$~\cite{Gursoy:2018yai,Gursoy:2014aka,Sun:2023adv,Panda:2026lgj,Demircik:2026ctl,Nakamura:2022ssn}. The directed flow splitting between charged hadrons, as well as between $D^0$ and $\bar{D^0}$, has been measured by the STAR and ALICE experiments~\cite{STAR:2016cio,STAR:2019clv,ALICE:2019sgg,STAR:2023bzh,STAR:2023jdd}. The charge splitting of the directed-flow slope near midrapidity for identified hadrons in peripheral Au+Au and isobar collisions is qualitatively consistent with an electromagnetic contribution~\cite{STAR:2023jdd}. These measurements provide constraints on the event-averaged electromagnetic response of the QGP. However, the electromagnetic field fluctuations remain poorly explored in experiments. The width of the event-by-event flow splitting probes a different aspect of the response and can remain finite even when the mean splitting vanishes.

In this work, we study how event-by-event electromagnetic field fluctuations are reflected in the charge-dependent directed and elliptic flow of charged pions in Au+Au collisions at $\sqrt{s_{NN}}$= 200 GeV. We use Monte Carlo Glauber initial conditions and evolve the bulk medium with the viscous hydrodynamic component of iEBE-VISHNU~\cite{Shen:2014vra}. The time-dependent electromagnetic fields are calculated from Maxwell's equations with a constant electrical conductivity of the QGP. Following the perturbative approach of Refs.~\cite{Gursoy:2018yai,Gursoy:2014aka}, we evaluate a charge-dependent drift in the local rest frame at freeze-out and use it to calculate the pion flow. The results show that the field fluctuations at the collision center at the initial stage decrease with increasing impact parameter, consistent with findings in Refs.~\cite{Bzdak:2011yy,Deng:2012pc,Zhao:2019crj}. By contrast, the fluctuations of the fields averaged over the freeze-out surface increase, which leads to an increasing trend of charge-dependent flow fluctuations. The coefficients of sine harmonics in the Fourier expansion of the final-state particle azimuthal angle have negligible mean charge differences but retain finite event-by-event fluctuations, indicating comparable in-plane and out-of-plane electromagnetic field fluctuations. Moreover, the width of charge-dependent flow fluctuations is comparable to the event-averaged charge splitting, suggesting a statistically achievable effect in experiments.  

\section{Model setup}
\label{sec:Model}
In this work, we employ the iEBE-VISHNU framework~\cite{Shen:2014vra} to simulate the bulk evolution of Au+Au collisions on an event-by-event basis. The initial entropy density profile in the transverse plane is generated with the Monte Carlo Glauber model, where the fluctuating nucleon positions lead to event-by-event variations in the initial geometry. These fluctuations provide the background for the charge-dependent flow fluctuations studied in this work.

Starting from the Glauber initial condition, we perform a $2+1$-dimensional relativistic viscous hydrodynamic evolution under the assumption of longitudinal boost invariance. The hydrodynamic calculation uses the s95p equation of state with partial chemical equilibrium (s95p-PCE). The freeze-out hypersurface is defined by the energy density criterion $e_{\mathrm{f}}=0.18~\mathrm{GeV/fm^3}$, which corresponds to a freeze-out temperature of $T_{\mathrm{f}}\approx 144$ MeV in the adopted equation of state.

In the present calculation, the electromagnetic field is not coupled self-consistently to the hydrodynamic equations. Instead, it is introduced as an external perturbation only at the freeze-out stage. The hydrodynamic evolution therefore determines the bulk medium and the freeze-out hypersurface, while the electromagnetic response is incorporated afterward as a correction to the motion of charged particles.

For each fluid cell on the freeze-out surface, we evaluate the electromagnetic-field-induced drift velocity and add it to the local flow velocity in the fluid rest frame. The corrected velocity field is then transformed back to the laboratory frame. The momentum distribution of hadrons is finally obtained with the Cooper-Frye prescription~\cite{Cooper:1974mv}. In this work, we focus on the charge-dependent flow observables of $\pi^+$ and $\pi^-$, and the results shown below are obtained in the transverse-momentum interval $1<p_T<2$ GeV unless stated otherwise. The treatment of the electromagnetic fields and the corresponding force-balance equation will be discussed in the next section.
\section{Electromagnetic field}
\label{sec:Electromagnetic}

The electromagnetic fields $\vec{E}$ and $\vec{B}$ are obtained by solving Maxwell’s equations with a constant electrical conductivity $\sigma_{\rm el}$,
\begin{align}
(\nabla^2-\partial_t^2-\sigma_{\rm el}\partial_t)\vec{B} &= -\vec{\nabla}\times\vec{J}, \label{eq:1} \\
(\nabla^2-\partial_t^2-\sigma_{\rm el}\partial_t)\vec{E} &= \frac{1}{\epsilon}\vec{\nabla}\rho+\partial_t\vec{J}, \label{eq:2}
\end{align}
where the charge density $\rho$ and current density $\vec{J}$ act as the sources. We first set $\sigma_{\rm el}=0$ to calculate the electromagnetic fields at $t=0$, taking all protons as the sources of charge and current. For the electromagnetic fields at freeze-out points, we use $\sigma_{\rm el}=0.023~\mathrm{fm}^{-1}$ to simulate time evolution, following Refs.~\cite{Gursoy:2018yai,Gursoy:2014aka}. For each fluid cell on the freeze-out surface, the drift velocity $\vec{v}$ is determined from the force-balance equation~\cite{Gursoy:2014aka},
\begin{equation}
\begin{aligned}[b]
q\vec{v}\times\vec{B}^{\rm{lrf}}+q\vec{E}^{\rm{lrf}}-\mu m\vec{v}=0,
\end{aligned}
\label{eq:3}
\end{equation}
which is solved in the local rest frame of the fluid, where $\vec{E}^{\rm{lrf}}$ and $\vec{B}^{\rm{lrf}}$ denote the electromagnetic fields evaluated in this local rest frame. This induced $\vec{v}$ finally generates charge-dependent flow, which is defined by the transverse Fourier expansion,
\begin{equation}
    \frac{dN}{d\Delta\phi} \propto 1+\sum_{n=1}^{\infty} 2v_n\cos(n\Delta \phi)+2a_n\sin(n\Delta \phi),
    \label{eq:Fourier Series}
\end{equation}
where $\Delta\phi = \phi-\Psi$ is the azimuthal angle with respect to the reaction plane $\Psi$. $v_n$ defines collective flow, and $a_n$ is generally zero on event average. 

\begin{figure}[!htbp]
  \centering
  \includegraphics[width=0.67\columnwidth]{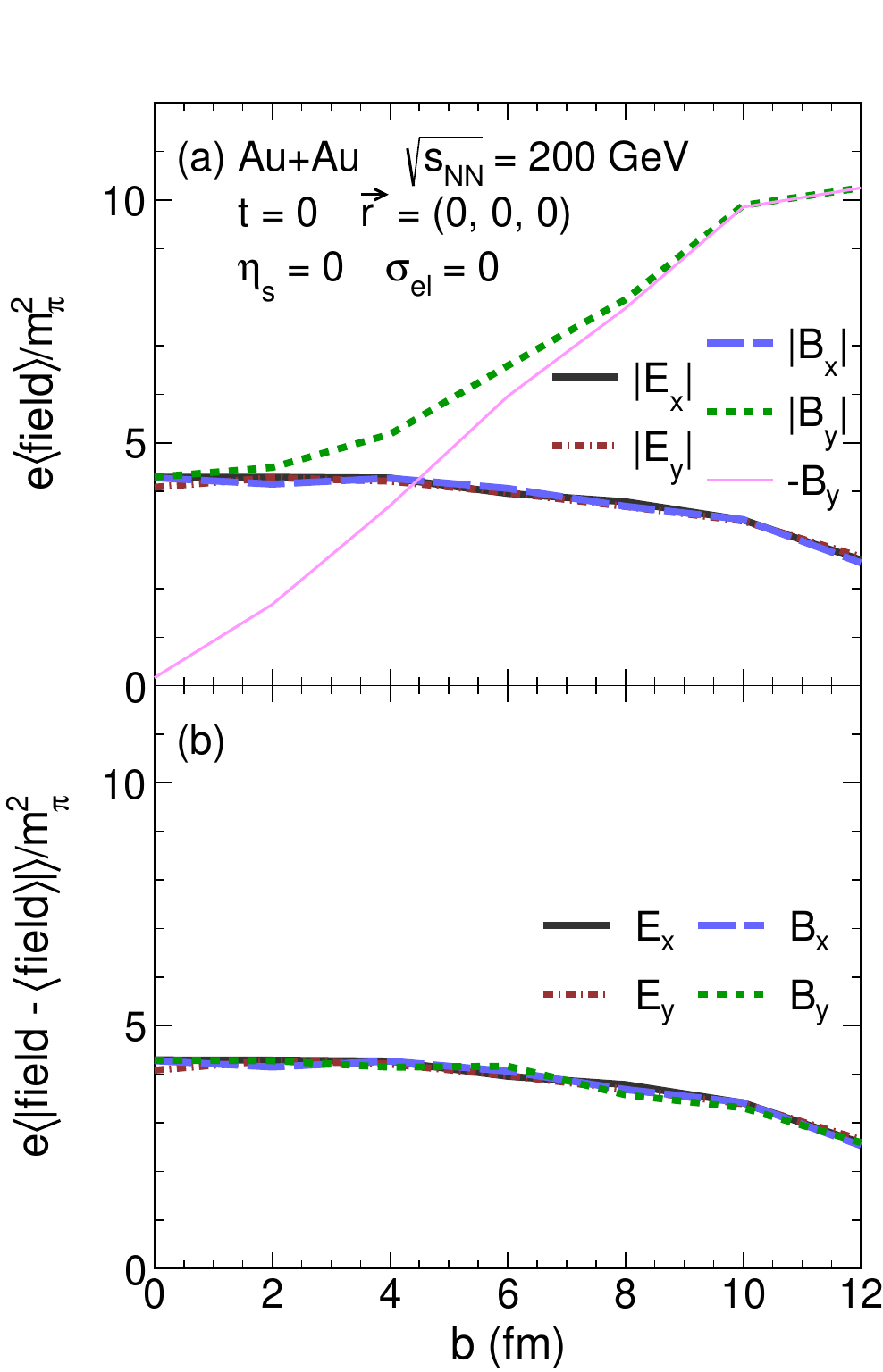}
  \caption{Electromagnetic fields at the spacetime point $\vec{r}=(0,0,0)$ and $t=0$ in Au+Au collisions at $\sqrt{s_{NN}}=200$ GeV, shown as functions of impact parameter $b$. Panel (a) displays the event-averaged magnitudes $\langle |E_x| \rangle$, $\langle |E_y| \rangle$, $\langle |B_x| \rangle$, and $\langle |B_y| \rangle$, together with $\langle -B_y \rangle$. Panel (b) presents the event-by-event fluctuation measures $\langle |E_x-\langle E_x\rangle| \rangle$, $\langle |E_y-\langle E_y\rangle| \rangle$, $\langle |B_x-\langle B_x\rangle| \rangle$, and $\langle |B_y-\langle B_y\rangle| \rangle$.}
  \label{fig:EearlyEMFields}
\end{figure}

For the first step, we repeat the calculations of Refs.~\cite{Bzdak:2011yy,Deng:2012pc} for the magnetic field strength at $t=0$ and $\vec{r}=(0,0,0)$ using our framework. Figure~\ref{fig:EearlyEMFields} presents the results of the analytical solution of Maxwell’s equations with $\sigma_{\rm el}=0$, where all protons before the collision are treated as charge sources. In Fig.~\ref{fig:EearlyEMFields}(a), $\langle -B_y\rangle$ agrees with Ref.~\cite{Bzdak:2011yy}, whereas $\langle |B_x|\rangle$ and $\langle |B_y|\rangle$ are smaller than the corresponding values reported there. In our calculation, each proton is described by a Gaussian profile with a width of $0.4084$ fm, while Ref.~\cite{Bzdak:2011yy} adopts point-like sources together with a minimum distance requirement of $0.3$ fm. Once the Gaussian width is reduced to $0.3$ fm, our results become consistent with Ref.~\cite{Bzdak:2011yy}. At the field point $(0,0,0)$, $\langle E_x\rangle$, $\langle E_y\rangle$, and $\langle B_x\rangle$ are all zero, so $\langle |E_x|\rangle$, $\langle |E_y|\rangle$, and $\langle |B_x|\rangle$ directly reflect the corresponding event-by-event fluctuations. By contrast, $\langle -B_y\rangle$ remains positively finite. As a result, the difference between $\langle |B_y|\rangle$ and $\langle -B_y\rangle$ does not represent directly the fluctuation strength. Figure~\ref{fig:EearlyEMFields}(b) displays $\langle |B_y-\langle B_y\rangle|\rangle$, together with the analogous quantities for $E_x$, $E_y$, and $B_x$, as functions of $b$. All four components exhibit comparable fluctuation magnitudes over the full $b$ range, and their values gradually decrease as $b$ increases. This behavior indicates that, at the initial time and at the collision center, the event-by-event fluctuations of the four field components are of similar size.

\begin{figure}[!htbp]
  \centering
  \includegraphics[width=0.67\columnwidth]{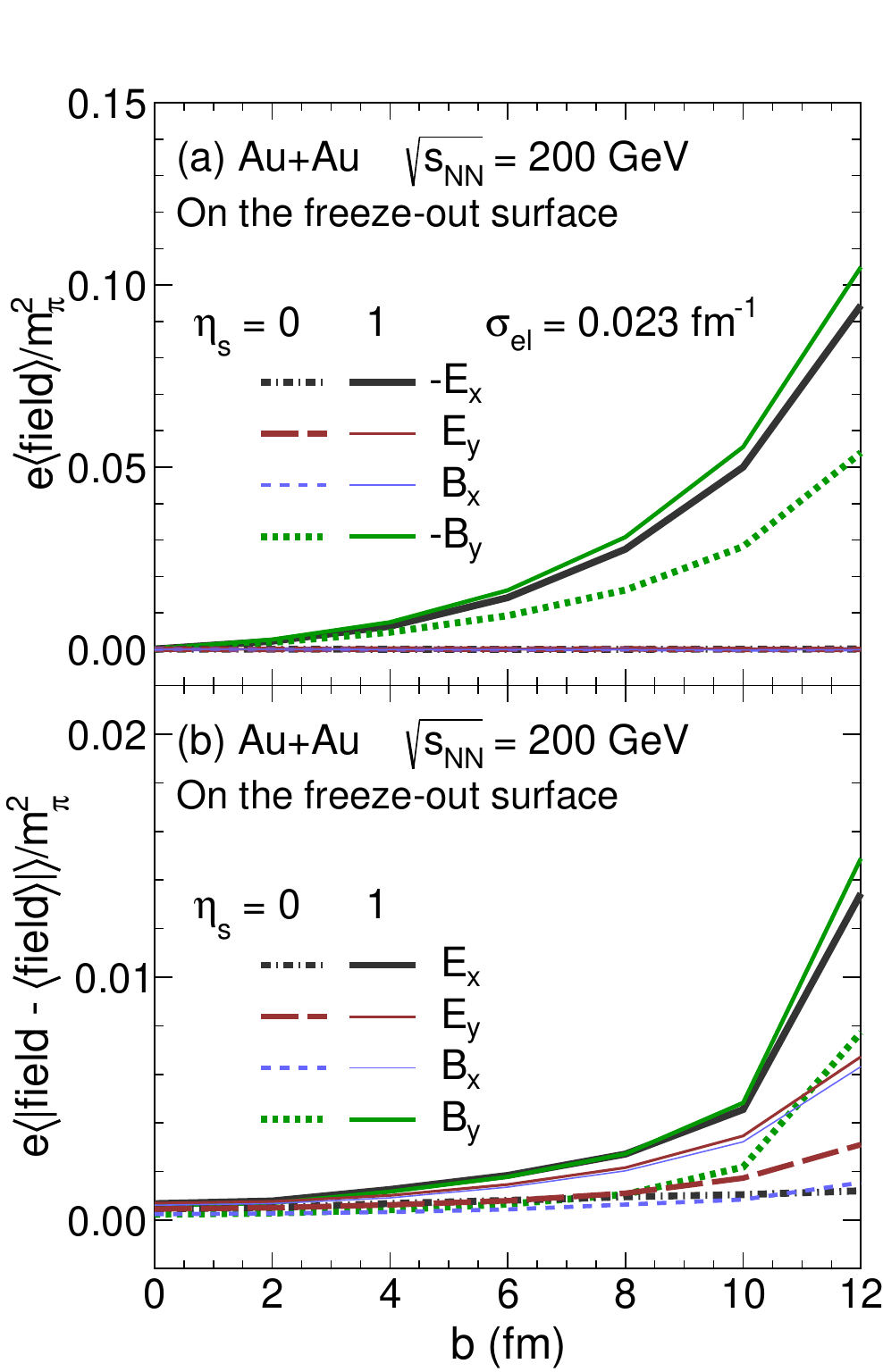}
  \caption{Electromagnetic fields on the freeze-out surface in Au+Au collisions at $\sqrt{s_{NN}}=200$ GeV, plotted as functions of impact parameter $b$ after averaging over all field points in each event. Panel (a) shows the event-averaged values of $E_x$, $E_y$, $B_x$, and $B_y$. Panel (b) gives the corresponding event-by-event fluctuation measures.}
  \label{fig:EM-fields at freeze-out}
\end{figure}

Figure~\ref{fig:EM-fields at freeze-out} shows the fields obtained from the analytical solution with $\sigma_{\rm el}=0.023~\mathrm{fm}^{-1}$, where the post-collision spectators and participants are used as the sources. In each event, the fields are first averaged over all field points on the freeze-out surface; the event averages and their fluctuations are then evaluated from these surface-averaged quantities. In Fig.~\ref{fig:EM-fields at freeze-out}(a), at space-time rapidity $\eta_s=0$, the event-averaged values of $E_x$, $E_y$, and $B_x$ remain consistent with zero, while $\langle -B_y\rangle$ increases monotonically with $b$. At $\eta_s=1$, $\langle E_y\rangle$ and $\langle B_x\rangle$ remain close to zero, whereas $\langle -E_x\rangle$ and $\langle -B_y\rangle$ both grow with $b$. The nonzero $\langle -E_x\rangle$ comes from the spectator Coulomb field and the Faraday induction effect, which becomes increasingly asymmetric between forward and backward rapidity as the collisions become more peripheral.

Figure~\ref{fig:EM-fields at freeze-out}(b) shows the corresponding event-by-event fluctuations. At $\eta_s=0$, the fluctuations of $E_x$, $E_y$, $B_x$, and $B_y$, represented by $<|\mathcal{O-\bar{O}}|>$, all increase with $b$. A similar trend appears at $\eta_s=1$. For $b>10$ fm, however, the fluctuations of $E_x$ and $B_y$ become markedly larger than those of $E_y$ and $B_x$. This pattern implies that the fluctuations of in-plane charge splitting could be more prominent than those in the out-of-plane direction in very peripheral events. The fluctuations of the electromagnetic fields on the freeze-out surface receive contributions from the field fluctuations and the event-by-event variations of the space-time distribution of the medium. Even with constant electromagnetic fields, the fluctuations of the medium can cause variations in how it behaves under these fields. In central collisions, the electromagnetic field fluctuations dominate, as the volume of the medium is large (more stable). In peripheral collisions, the medium volume is small, so the sensitivity to fluctuations is significantly amplified. Moreover, the medium freezes out earlier in peripheral collisions, further increasing the strength of the electromagnetic field effect.

\section{Charge splitting with respect to the reaction plane}
\label{sec:flow}

We first apply the $\vec{v}$ obtained from Eq.~(\ref{eq:3}) to the freeze-out surface and then boost it back to the laboratory frame~\cite{Gursoy:2018yai}. The particle distribution in momentum space is subsequently calculated with the Cooper-Frye formula~\cite{Cooper:1974mv},
\begin{equation}
\begin{aligned}[b]
\frac{dN}{p_{T}dp_{T}dyd\phi}= & \frac{g}{(2\pi)^3}\int_{\Sigma}p^{\mu}d\sigma_{\mu} \\
& \times\left[f_0+f_0(1\mp f_0)\frac{p^\mu p^\nu\pi_{\mu\nu}}{2T^2(e+P)}\right],
\end{aligned}
\label{eq:4}
\end{equation}
where $g$ is the spin degeneracy factor, and the shear-stress tensor $\pi^{\mu\nu}$, energy density $e$, temperature $T$, and pressure $P$ are evaluated on the freeze-out surface. The equilibrium distribution function $f_0$ is given by
\begin{equation}
\begin{aligned}[b]
f_0=\frac{1}{{\rm exp}[(p\cdot V)/T]\pm1},
\end{aligned}
\label{eq:5}
\end{equation}
where $V$ denotes the charge-dependent fluid four-velocity after including the electromagnetic-field-induced correction. From the particle spectrum, the rapidity-differential coefficients $v_n$ and $a_n$ are defined as
\begin{align}
v_n(y) &= \frac{\int dp_Td\phi p_T\frac{dN}{p_Tdp_Tdyd\Delta \phi}\cos\big[ n(\Delta\phi)\big]}{\int dp_Td\phi p_T\frac{dN}{p_Tdp_Tdyd\Delta\phi}}, \label{eq:6} \\
a_n(y) &= \frac{\int dp_Td\phi p_T\frac{dN}{p_Tdp_Tdyd\Delta \phi}\sin\big[n(\Delta \phi)\big ]}{\int dp_Td\phi p_T\frac{dN}{p_Tdp_Tdyd\Delta \phi}}. \label{eq:7}
\end{align}
The charge differences are then introduced as $\Delta v_n=v_n^+-v_n^-$ and $\Delta a_n=a_n^+-a_n^-$.

\begin{figure}[!htbp]
  \centering
  \includegraphics[width=1.00\columnwidth]{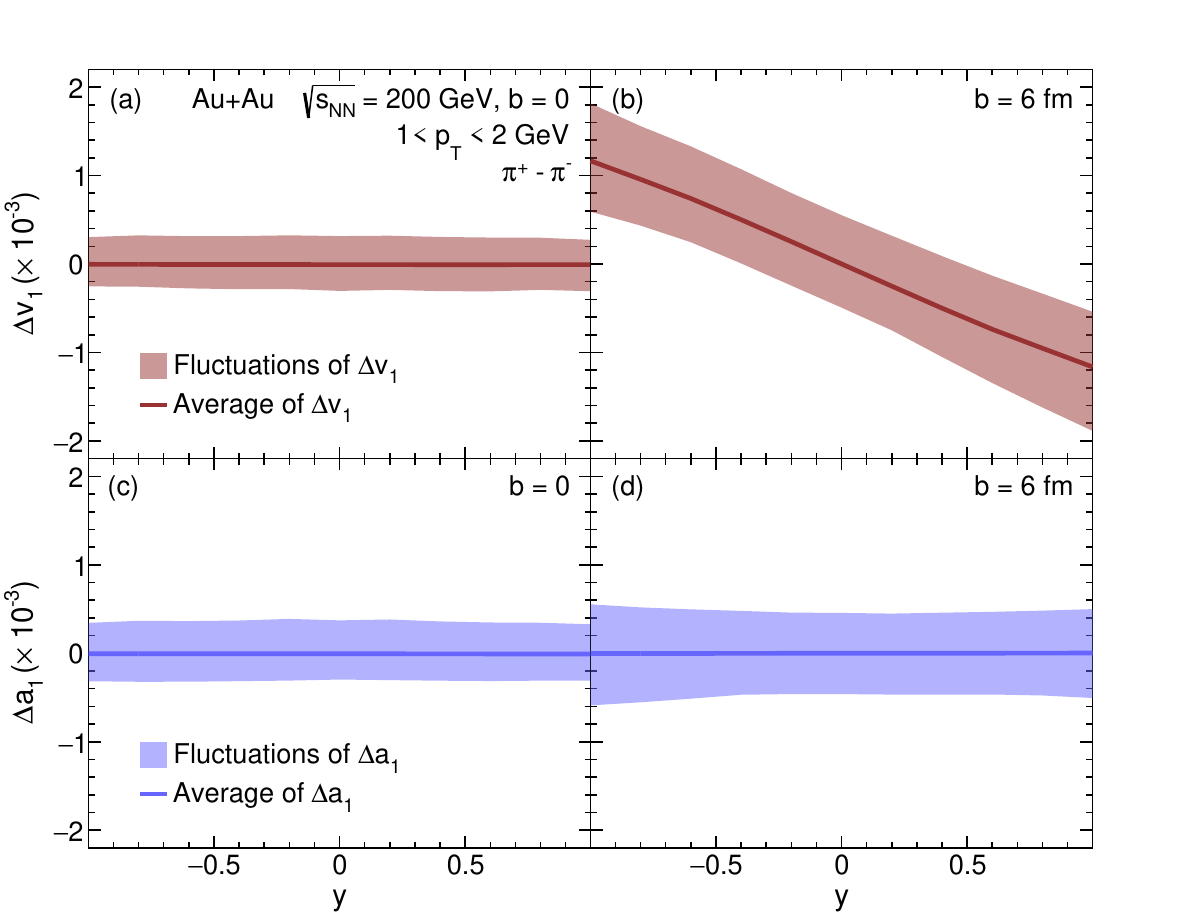}
  \caption{Charge differences of $v_1$ and $a_1$ for $\pi^+$ and $\pi^-$ as a function of rapidity $y$ in Au+Au collisions at $\sqrt{s_{NN}}=200$ GeV. Panels (a) and (b) show the event-by-event results of $\Delta v_1$ together with the event average for impact parameters $b=0$ and $b=6$ fm, respectively. Panels (c) and (d) present the corresponding $\Delta a_1$ results. The transverse-momentum interval is $1<p_T<2$ GeV.}
  \label{fig:FirstOrderCoefficients}
\end{figure}

Figure~\ref{fig:FirstOrderCoefficients}(a) shows $\Delta v_1$ as a function of $y$ for $b=0$. The event-averaged curve stays at zero over the whole rapidity interval, while finite event-by-event scatter remains visible around it. Figure~\ref{fig:FirstOrderCoefficients}(b) displays the corresponding result for $b=6$ fm. In this case, the averaged $\Delta v_1$ shows a negative slope, consistent with early studies~\cite{Gursoy:2018yai,Gursoy:2014aka,Nakamura:2022ssn,Panda:2026lgj,Demircik:2026ctl}. The spread of the event distributions becomes broader than that at $b=0$ fm, reflecting a stronger fluctuation of the electromagnetic fields seen in Fig.~\ref{fig:EM-fields at freeze-out}(b). The out-of-plane charge splitting is reflected by $\Delta a_1$, which stays at zero on average for both $b=0$ and $b=6$ fm, because the averaged out-of-plane electromagnetic fields are zero. However, the fluctuations of $\Delta a_1$ are comparable to those of $\Delta v_1$, showing that the out-of-plane flow response can fluctuate as strongly as the in-plane response.

\begin{figure}[!htbp]
  \centering
  \includegraphics[width=1.00\columnwidth]{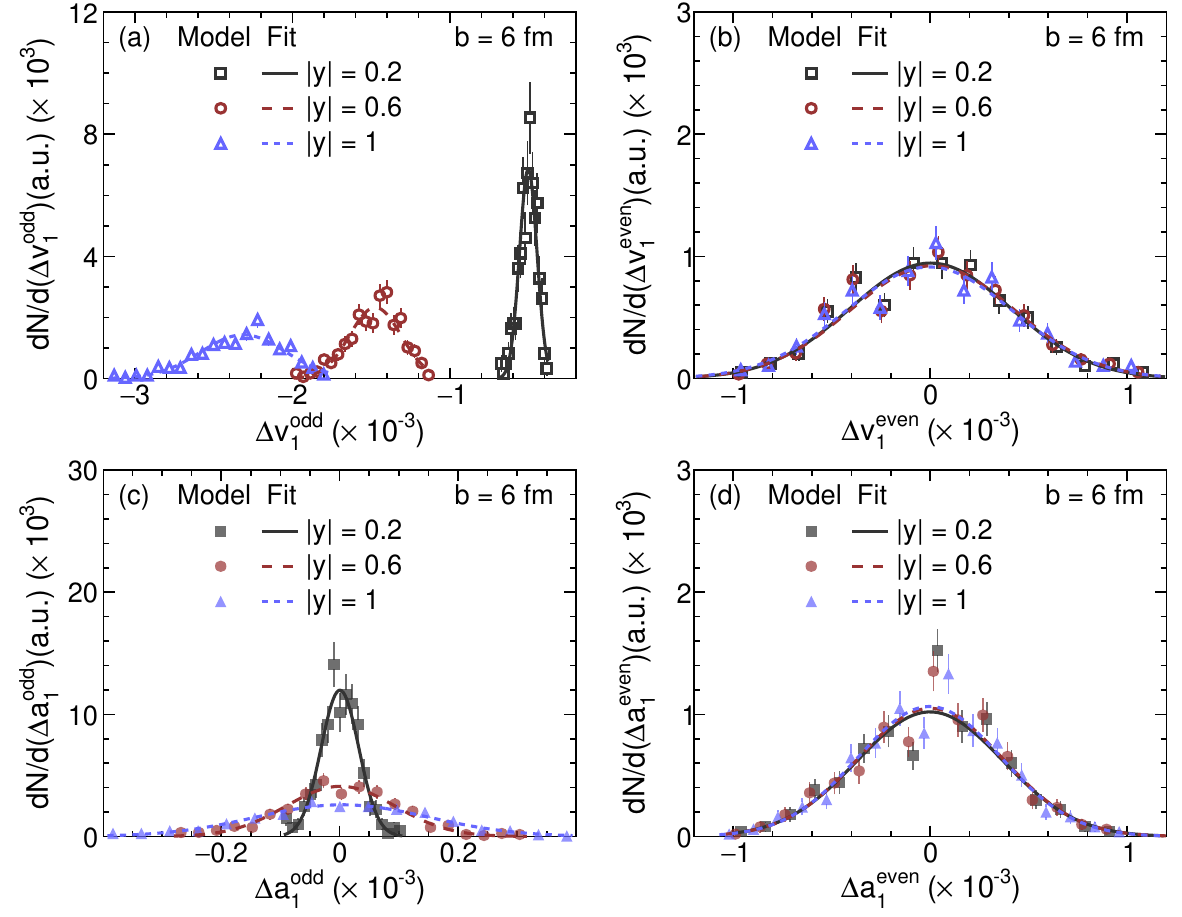}
  \caption{Rapidity-odd and even components of in-plane and out-of-plane charge splittings between $\pi^+$ and $\pi^-$ at $b=6$ fm at different rapidities. Panel (a) shows event-by-event distributions of $\Delta v_1^{\rm odd} (|y|) = \Delta v_1(y) -\Delta v_1(-y)$. Panel (b) shows the rapidity-even component, $\Delta v_1^{\rm even}(|y|) = \Delta v_1(y) +\Delta v_1(-y)$. The out-of-plane charge splittings, $\Delta a_1^{\rm odd}$ and $\Delta a_1^{\rm even}$, are plotted in panels (c) and (d), respectively. Each distribution is fitted with a Gaussian function.}
  \label{fig:v1a1_distribution}
\end{figure}

To separate rapidity-odd and even components in the fluctuations, we define $\Delta v_1^{\rm odd}(|y|) = \Delta v_1(y) -\Delta v_1(-y)$ and $\Delta v_1^{\rm even}(|y|) = \Delta v_1(y) +\Delta v_1(-y)$, with analogous definitions for $\Delta a_1^{\rm odd}$ and $\Delta a_1^{\rm even}$. Figure~\ref{fig:v1a1_distribution} shows distributions of the rapidity-odd and rapidity-even components for $\Delta v_1$ and $\Delta a_1$ at $|y|=$ 0.2, 0.6 and 1 for $b=$ 6 fm. The $y$-axis is in arbitrary units, and the markers represent simulation results. The distribution at each rapidity is fitted by a Gaussian function, as shown by the curves.  Panel (a) shows that the $\Delta v_1^{\rm odd}$ component has a larger magnitude in both the mean and width towards more forward rapidity, which is consistent with the magnitude variations in the electromagnetic-field averages and fluctuations between $\eta_s=$ 0 and 1 shown in Fig.~\ref{fig:EM-fields at freeze-out}. The spectator-induced transverse force can have a rapidity-odd component because the projectile and target spectators move in opposite directions. The $\Delta v_1^{\rm even}$ in panel (b), on the other hand, shows no rapidity dependence, and the means are consistent with zero because of left-and-right symmetry on event average. The rapidity-even fluctuations come from the Coulomb field of participants, event-by-event differences in the spectator-induced fields at a given $y$, as well as the event-by-event freeze-out time. The leading order of the rapidity-odd effect is proportional to $y$ (the next order is proportional to $y^3$), and the first order of the rapidity-even effect is simply independent of $y$ (the next order is proportional to $y^2$). Panels (c) and (d) show the out-of-plane charge splitting. The width of the $\Delta a_1^{\rm odd}$ distribution has a rapidity dependence similar to that of $\Delta v_1^{\rm odd}$, while the mean values remain zero, as the averaged $E_y$ and $B_x$ are zero. The $\Delta a_1^{\rm even}$ distributions are also similar to the $\Delta v_1^{\rm even}$, showing no dependence on rapidity.

\begin{figure}[!htbp]
  \centering
  \includegraphics[width=0.67\columnwidth]{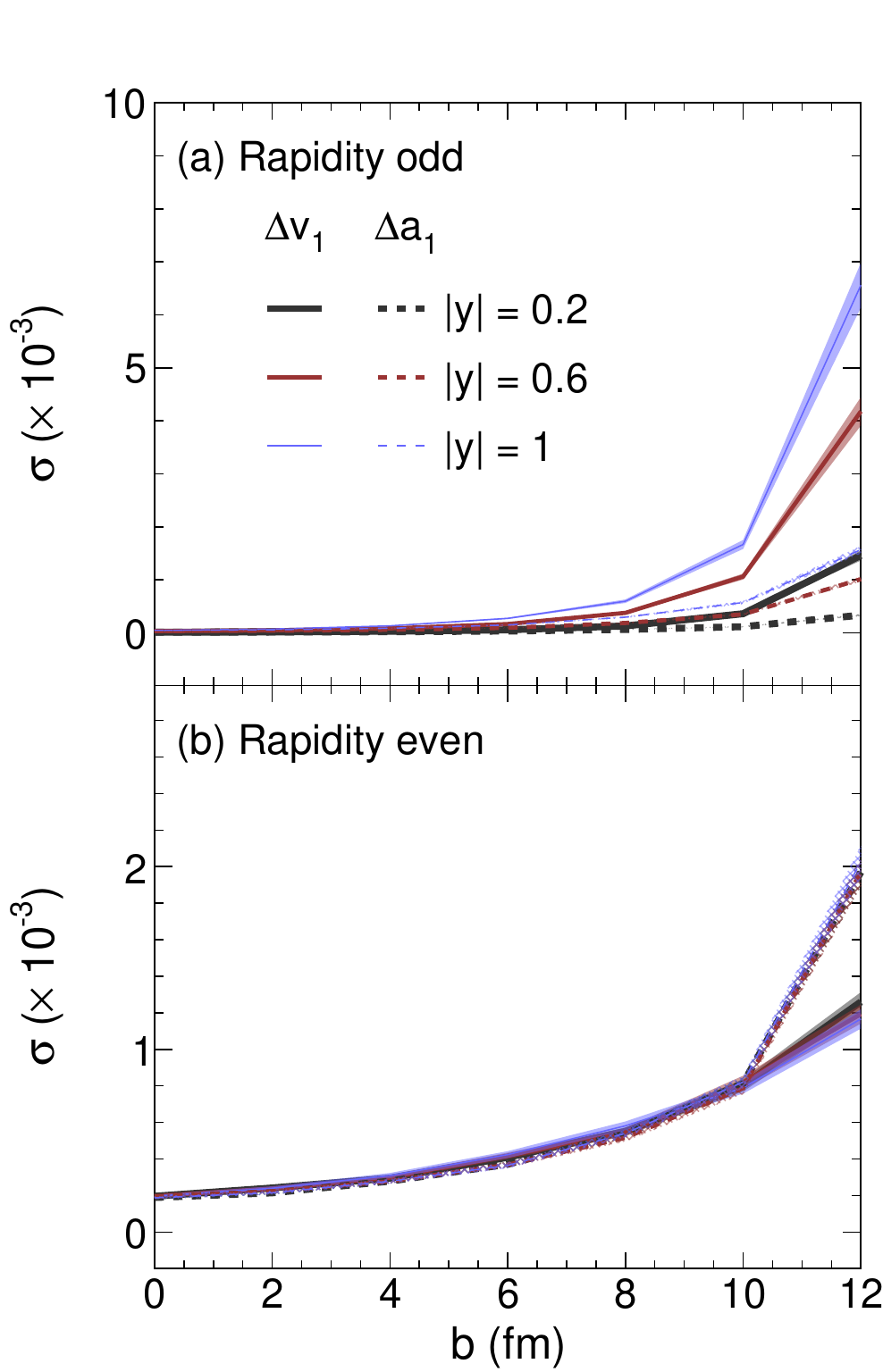}
  \caption{Gaussian widths of the rapidity-odd (a) and rapidity-even (b) components of $\Delta v_1$ (solid curves) and $\Delta a_1$ (dashed curves) as functions of impact parameter at $|y|=$ 0.2, 0.6 and 1.}
  \label{fig:v1a1_width_distribution}
\end{figure}

Figure~\ref{fig:v1a1_width_distribution} represents the Gaussian widths of $\Delta v_1^{\rm odd}$, $\Delta v_1^{\rm even}$, $\Delta a_1^{\rm odd}$, and $\Delta a_1^{\rm even}$ as functions of impact parameter for $|y|=$ 0.2, 0.6, and 1, respectively. Panel (a) shows rapidity-odd fluctuations. Both the in-plane and out-of-plane charge-dependent fluctuations increase with impact parameter, while the in-plane fluctuations (dominated by $E_x$ and $B_y$) are larger than the out-of-plane fluctuations (dominated by $E_y$ and $B_x$) in peripheral collisions. Since $\Delta a_1$ is fluctuation driven, its average vanishes because the event-averaged $E_y$ and $B_x$ are zero, as shown in Fig.~\ref{fig:EM-fields at freeze-out}. The finite event-by-event $\Delta a_1$ originating from the electromagnetic-field fluctuations is phenomenologically similar to the CME effect, but without the presence of a chirality imbalance in the medium, and is therefore a background contribution to the CME measurements. In experiments, the CME signal is measured by taking a difference between in-plane and out-of-plane charge dipoles. The charge-dependent $\Delta \gamma =\gamma^{+-}-\gamma^{--/++}$, where $\gamma^{\alpha\beta} = \cos(\phi^\alpha + \phi^\beta - 2 \Psi)$, compares in-plane and out-of-plane two-particle correlations and can be sensitive to the event-by-event difference between $\Delta v_1$ and $\Delta a_1$. Specifically, we have the following relationship:
\begin{equation}
\begin{aligned}
\Delta\gamma &= \gamma^{+-} - \tfrac12(\gamma^{++}+\gamma^{--}) \\
 &= v_1^+v_1^- - a_1^+a_1^-
    - \tfrac12\big[(v_1^+)^2-(a_1^+)^2 +(v_1^-)^2-(a_1^-)^2\big] \\
 &= \tfrac12\big[(\Delta a_1)^2-(\Delta v_1)^2\big].
\end{aligned}
\label{eq:DeltaGamma}
\end{equation}
For a symmetric rapidity interval, the rapidity-odd effect shall be canceled on average. 

The fluctuations of $\Delta v_1^{\rm even}$ and $\Delta a_1^{\rm even}$ are shown in panel (b) of Fig.~\ref{fig:v1a1_width_distribution}. The rapidity-even effect is generated from the electric field of the plasma, number fluctuations of spectators and participants even for a given impact parameter, as well as freeze-out time fluctuations. We see that these rapidity-even fluctuations show no rapidity dependence to first order. Nevertheless, the impact parameter dependence of these fluctuations is clear, with the width of out-of-plane fluctuations being more significant at $b=12$ fm. Notably, the difference between $(\Delta v_1^{\rm even})^2$ and $(\Delta a_1^{\rm even})^2$ does not vanish even in a symmetric rapidity acceptance, although the difference is small below $b=$ 10 fm.

\begin{figure}[!htbp]
  \centering
  \includegraphics[width=1.00\columnwidth]{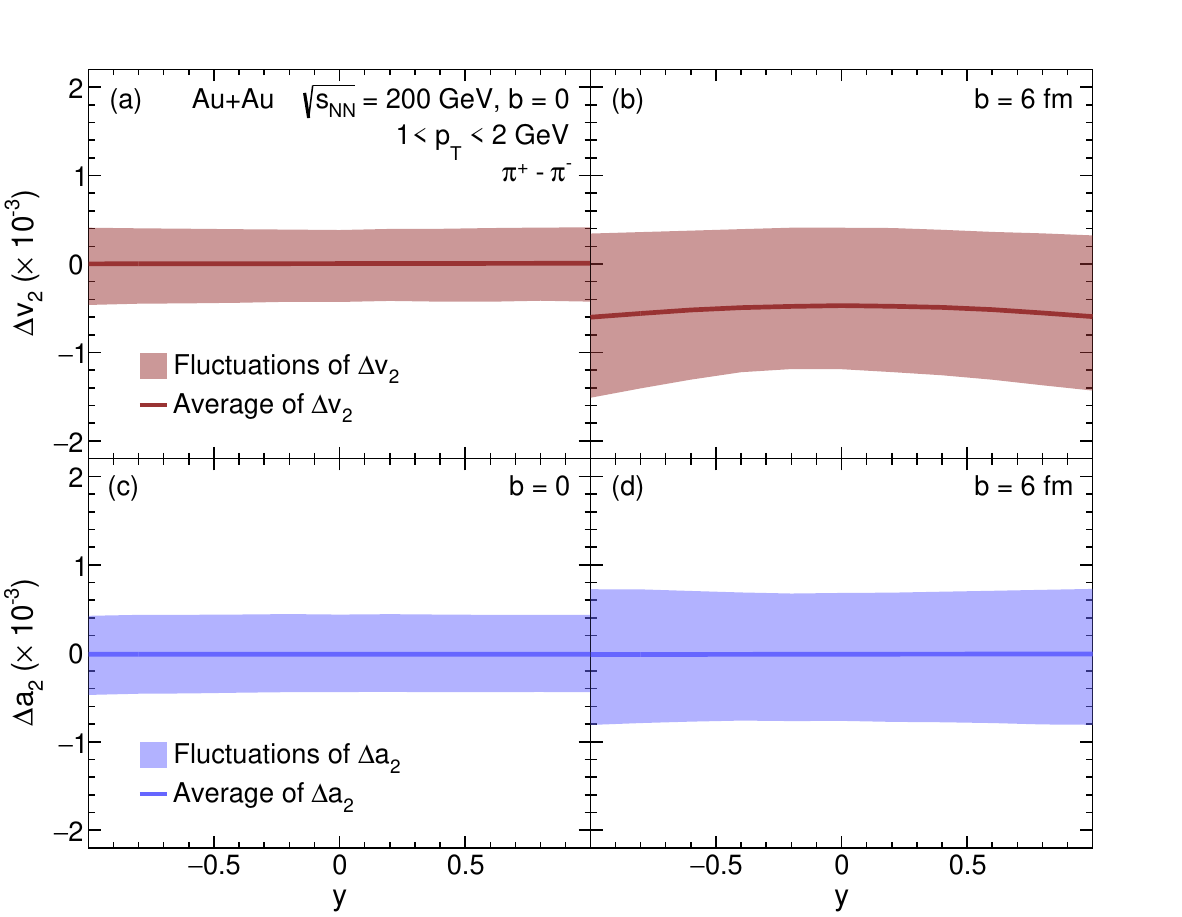}
  \caption{Charge differences of $v_2$ and $a_2$ for $\pi^+$ and $\pi^-$ as a function of rapidity $y$ in Au+Au collisions at $\sqrt{s_{NN}}=200$ GeV. Panels (a) and (b) show the event-by-event results of $\Delta v_2$ together with the event average for impact parameters $b=0$ and $b=6$ fm, respectively. Panels (c) and (d) present the corresponding $\Delta a_2$ results. The transverse-momentum interval is $1<p_T<2$ GeV.}
  \label{fig:v2a2_rapidity}
\end{figure}

The second harmonic Fourier coefficients are shown in Figure~\ref{fig:v2a2_rapidity}. For $n=$ 2, the azimuthal periodicity is $\pi$, which means that it is only sensitive to the in-plane and out-of-plane difference, not the left-right (up-down) asymmetry of the electromagnetic fields along $x$ ($y$) axes. Therefore, the event-averaged $\Delta v_2$ is rapidity-even in symmetric collisions, such as Au+Au. Its magnitude is larger at $b=$ 6 fm than at $b=0$ fm, as shown in panels (a) and (b). Individual events can also have a rapidity-odd $\Delta v_2$, as long as the forward and backward electromagnetic fields are not exactly identical. The event-by-event distributions are indicated by color bands. The width of the $\Delta v_2$ distribution at $b=$ 6 fm is larger than that at $b=$ 0 fm, which indicates stronger fluctuations in more peripheral collisions. The corresponding orthogonal component, $\Delta a_2$, is shown in panels (c) and (d). The event-averaged $\Delta a_2$ is zero at both impact parameters, while it is non-zero on an event-by-event basis, with the widths of its event-by-event fluctuations being comparable to those of $\Delta v_2$.

\begin{figure}[!htbp]
  \centering
  \includegraphics[width=1.00\columnwidth]{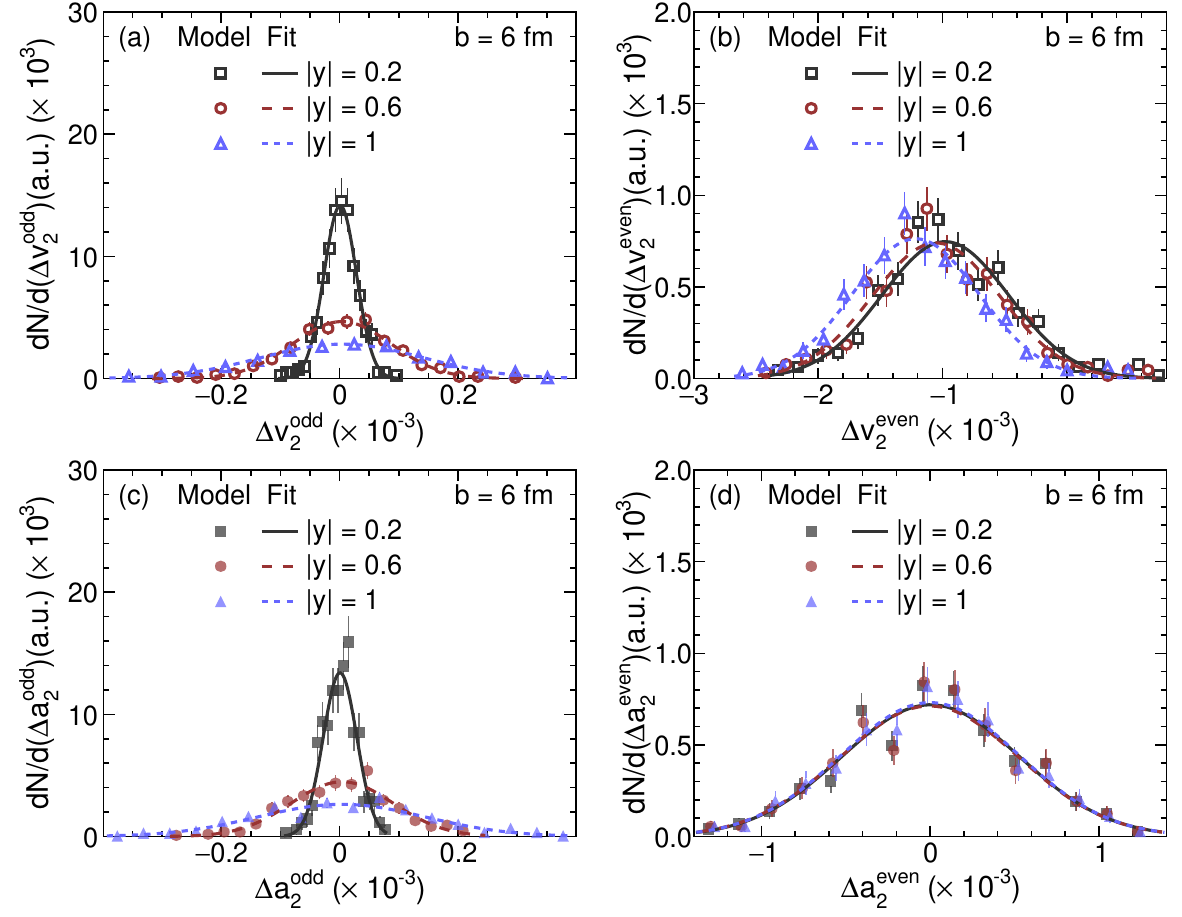}
  \caption{Event-by-event distributions of rapidity-odd and even components of $\Delta v_2$ and $\Delta a_2$ at $b=$ 6 fm for different absolute rapidities. Panel (a) shows event-by-event distributions of $\Delta v_2^{\rm odd} (|y|) = \Delta v_2(y) -\Delta v_2(-y)$. Panel (b) shows the rapidity-even component, $\Delta v_2^{\rm even}(|y|) = \Delta v_2(y) +\Delta v_2(-y)$. The orthogonal quantities, $\Delta a_2^{\rm odd}$ and $\Delta a_2^{\rm even}$, are plotted in panels (c) and (d), respectively. Each distribution is fitted with a Gaussian function.}
  \label{fig:v2a2_distribution}
\end{figure}

The event-by-event distributions of $\Delta v_2$ and $\Delta a_2$ are shown in Figure~\ref{fig:v2a2_distribution}. Similar to the first-order harmonic, we separate rapidity-even and rapidity-odd components at $b=$ 6 fm with $|y|=$ 0.2, 0.6, and 1, respectively. The $\Delta v_2^{\rm odd}$ and $\Delta a_2^{\rm odd}$ distributions are centered at zero, but the fluctuation strengths, represented by the Gaussian widths, increase as the absolute rapidity increases. These rapidity-dependent fluctuations are also seen in $\Delta v_1^{\rm odd}$ and $\Delta a_1^{\rm odd}$, which mainly come from spectator-induced effects. On the other hand, the rapidity-even $\Delta v_2^{\rm even}$ and $\Delta a_2^{\rm even}$ are similar to the $\Delta v_1^{\rm even}$ and $\Delta a_1^{\rm even}$, showing no rapidity dependence except that the center values of $\Delta v_2^{\rm even}$ are not zero and slightly depend on $|y|$. The different rapidity dependences are consistent with a contribution from spectator-induced fields to the odd splitting and from the plasma electric field to the even splitting~\cite{Gursoy:2018yai}. However, the odd and even projections alone do not establish which sources dominate the fluctuations.

\begin{figure}[!htbp]
  \centering
  \includegraphics[width=0.67\columnwidth]{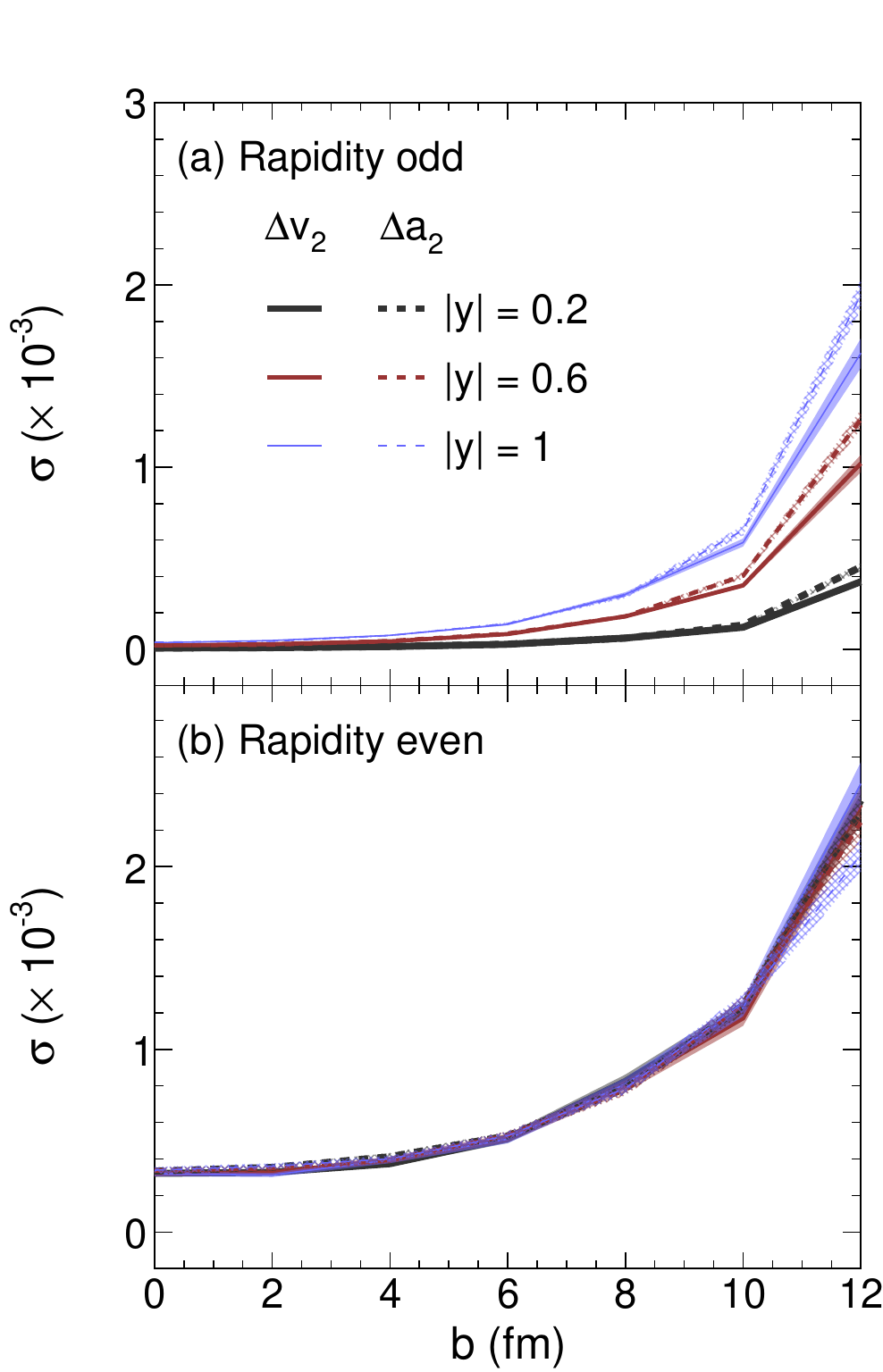}
  \caption{The Gaussian widths of rapidity-odd and even components of $\Delta v_2$ and $\Delta a_2$ as a function of impact parameter. Panel (a) shows rapidity-odd fluctuations caused by the event-by-event electromagnetic fields at $|y|=$ 0.2, 0.6 and 1, respectively. Panel (b) shows the rapidity-even components. The widths increase throughout the sampled impact-parameter range, while the even widths show a weak rapidity dependence.}
  \label{fig:v2a2_width_distribution}
\end{figure}

The distribution widths of rapidity-odd and even components of $\Delta v_2$ and $\Delta a_2$ are shown in Fig.~\ref{fig:v2a2_width_distribution} as functions of impact parameter for different rapidities. The rapidity-odd components have obvious rapidity dependence, with $\Delta a_2^{\rm odd}$ (solid lines) slightly larger than $\Delta v_2^{\rm odd}$ (dashed lines). Moreover, the fluctuation strengths of rapidity-odd components increase with impact parameter monotonically, with $\Delta v_2^{\rm odd}$ growing more rapidly than $\Delta a_2^{\rm odd}$. The rapidity-even components of the second-order coefficients show no rapidity dependence, and $\Delta v_2^{\rm even}$ has the same fluctuations as $\Delta a_2^{\rm even}$ in most of the impact parameter range. The Gaussian widths of rapidity-even and rapidity-odd $\Delta v_2$ and $\Delta a_2$ are comparable to those of $\Delta v_1$ and $\Delta a_1$, on the order of $10^-3$, and both increase with impact parameter. The event-by-event charge splitting in $v_2$, particularly the difference between $\Delta v_2$ and $\Delta a_2$, was proposed to be a signature of the chiral magnetic wave~\cite{Shen:2019puh,Burnier:2011bf,Yee:2013cya}. However, Fig.~\ref{fig:v2a2_width_distribution} shows that a similar charge-splitting effect can be from conventional electromagnetic interactions, particularly when the measured particles are from one side of rapidity.  

\FloatBarrier
\section{Summary}
\label{sec:summary}
In this work, we study the effects of event-by-event electromagnetic field fluctuations on the charge-dependent $v_1$, $a_1$, $v_2$ and $a_2$ of charged pions in Au+Au collisions at $\sqrt{s_{NN}}=$ 200 GeV. We use the iEBE-VISHNU model with event-by-event Glauber initial conditions to describe the bulk evolution of the medium. The electromagnetic fields are calculated from Maxwell's equations with constant electric conductivities, and their effects on the pion flow are studied through a charge-dependent drift at the freeze-out surface. In addition to the average charge-dependent flow, we find that the event-by-event fluctuations of the flow splitting can be significant. This result suggests that the electromagnetic field fluctuations can be explored as well in experiments through charge-dependent flow observables at the desired precision.

We find that the impact-parameter dependence of the electromagnetic field fluctuations averaged over the freeze-out surface is different from that at the initial collision center. At the initial time and at the origin, the field fluctuations decrease with increasing impact parameter, showing no direction dependence, and are consistent with early studies. By contrast, the fluctuations of the fields averaged at the freeze-out surface increase with impact parameter, and show a clear in-plane and out-of-plane difference. These results indicate that the electromagnetic response of the QGP is determined by the spatial distributions of the electromagnetic fields and the event-by-event distribution of the medium. The event-dependent sampling of the evolving fields can enhance the flow fluctuations in more peripheral collisions. 

The event-by-event widths of the charge-dependent Fourier coefficients are comparable in magnitude to the nonzero mean splittings, suggesting that these fluctuations may be accessible experimentally. For both harmonics, the rapidity-odd widths increase with impact parameter and exhibit clear absolute rapidity dependence, consistent with expectations that the leading order of the rapidity-odd effect is proportional to $y$. On the other hand, the rapidity-even widths vary little with rapidity, as the leading order of the even effect is independent of $y$. These results provide an experimentally accessible way to study the fluctuations of the electromagnetic fields in heavy-ion collisions.

\section*{Acknowledgments}
We thank Chun Sheng for sharing the iEBE-VISHNU code. This work was supported by the National Natural Science Foundation of China under Contract No. 12675183.

\bibliographystyle{elsarticle-num}
\bibliography{refs}

\end{document}